# Towards Zero-Trust Security in the Network Slicing for 6G Autonomous Vehicular Systems

Hisham Kholidy
Norther Illinois University
Department of Computer Science, Dekalb, IL
kholidy@niu.edu

Yusuf Elazzazi
Norther Illinois University
Department of Computer Science, Dekalb, IL
Z2073933@students.niu.edu

Sherif Abdelwahed
Dept. of Electrical and Computer Engineering, Virginia Commonwealth Univ.
sabdelwahed@vcu.edu

Andrew Karam
Air Force Research Lab, RGB, Rome, NY
andrew.karam@us.af.mil

YouJun CHOI /
Automated Driving System Research Center,
Korea Automotive Technology Institute
ychoi@katech.re.kr

## Abstract

The 6G networks will enable fully autonomous vehicles (AVs) by providing hyper-connectivity, ultra-low latency communication, and massive data processing, allowing for enhanced sensor fusion, real-time V2X (vehicle-to-everything) communication, and improved safety and efficiency. This work introduces a novel zero-trust framework that aims to s to safeguard 6G autonomous vehicles from malicious actors through continuous authentication and authorization, supplemented by localization, positioning, and planning information from the vehicle. The main contribution of this paper includes (1) introducing a proof-of-concept of an innovative ZT model tailored to protect 6G autonomous vehicles from intentionally misleading information, thereby enhancing security and reliability. (2) Introducing our recently developed hardware-in-the-loop 5G vehicle testbed.

Keywords: autonomous vehicles, V2X, 6G, zero trust, cybersecurity, network slice

## 1. Introduction

The 5G Automobile Industry projects mass deployment advanced connected vehicles to begin in 2026, with manufacturers already demonstrating cellular vehicle-to-everything (c-V2X) capabilities in automobiles across manufacturers and pedestrians. To enable the promises of 5G, network slicing continues to be an active research area. Efficient and secure implementation of network slicing will be crucial to enable widespread connectivity for C-V2X. With the expansion and integration of these technologies comes an ever-increasing attack surface. To mitigate the significant security risks associated with this expanded surface and the safety-critical nature of networked vehicles, Zero Trust security models are being investigated for integration with 5G networks [1, 2].

Several Standards Development Organizations (SDOs) are actively working on ZTA, frameworks, and standards. For example, the National Institute of Standards and Technology (NIST) has published a ZT architecture [3] to outline key ZT principles to promote a holistic and comprehensive approach to cybersecurity. Similarly, the Department of Defense (DoD)provided a ZT reference architecture [4], outlining seven ZT pillars to assist with categorizing capabilities and technologies that can perform ZT functions. The Cybersecurity and Infrastructure Security Agency (CISA) published ZT maturity model [5]. The maturity model includes five pillars, each pillar including details for cross-cutting capabilities to support interoperability of functions across pillars. Furthermore, P3219/D2.0 [6] is an approved IEEE draft standard for a blockchain-based ZT framework for the IoT, ensuring secure and trustworthy interoperability within IoT ecosystems. Reviewing these studies reveals that applying a ZT model to a VANET scenario faces several difficulties. The significant number of nodes and highly dynamic network topology are barriers to considering every possible conversation a node can have with another vehicle/RSU/resource point. Time sensitivity is also a crucial constraint. For instance, a few extra seconds without clear information in a self-driving car may cause a catastrophic event [7, 8].

The Main contributions of this paper include (1) proposing a proof-of-concept of an innovative ZT model tailored to protect 6G autonomous vehicles from intentionally misleading information, thereby enhancing security and reliability. 2) Introduce our recently developed 6G smart vehicle testbed, showcasing its feasibility and practicality. The remainder of this paper is organized as follows. Section 2 presents a literature review in 5G testbeds and Zero Trust Solutions, Section 3 discusses the application of Zero-trust in various environments such as the 5G/6G, V2I, and V2X Environments. Section 4 introduces our current testbed architecture. Section 5 introduces the proposed zero-trust system architecture. Section 6 introduces the proposed zero-trust data flow processes. Finally, 7 draws some concluding remarks and outlines future work.

## 2. Literature review in 5G testbeds and Zero Trust Solutions

### 2.1 V2X Testbeds

Many 5G testbeds have been proposed and implemented. Few of them, however, focus on network slicing or c-V2X. Due to the dynamic and critical nature of vehicle-network interactions, a detailed testbed can provide insight into how network slicing can effectively manage diverse Quality of Service (QoS) requirements of different V2X services. [9] introduces a small-scale testbed that connects a 1/10 scaled vehicle platform to a 5G network. They then evaluate uplink and downlink latency, as well as latency during radio handover. This testbed does not integrate network slicing. [10] introduces a prototype PC5 interface via Software Defined Radio (SDR). An SDR on a roadside unit connects to an SDR onboard the vehicle. This demonstrated the feasibility of a lab-scale PC5 link for V2X communication. [11] implements a 5G deployment that utilizes FlexRIC, Open5GS, two 5G modems, and two SDR to create an O-RAN oriented testbed for V2X. Two UPF’s are created to serve a URLLC and eMBB slice. This testbed enables slice testing but does not integrate V2X specific protocols. [12] introduces a simulation-based testbed that utilizes network slicing for V2X. This paper presents three scenarios to study the impact of UPF and V2X app placement, finding that an edge-based UPF provides the lowest latency for V2X communication.

### 2.2 Zero Trust in V2X and Slicing

Zero trust is an active research area for securing 5G and beyond networks from the ever-increasing threat landscape. As vehicles move towards cooperative driving and full autonomy, the communications enabling these technologies are no exception. The authors of [13] introduce a Zero Trust decentralized identity management system to overcome issues in identity management and continuous authentication and authorization. This system utilizes a permissioned blockchain to bind cryptographic identities to vehicles and infrastructure. This work was simulated using LTE-V2X in scenarios based on cooperative awareness between vehicles. The use of a blockchain for identity management eliminates reliance on a single centralized entity. [14] introduces a real-time ZT framework that enables trustworthy deployment and secure management of network slices in 5G open architecture. [15] introduces a continuous Authentication-based Blockchain Approach that integrates blockchain’s decentralization and transparency with a Zero Trust model in 5G-Enabled UAVs. [16] presents a framework for URLLC slicing and scheduling for 6G networks in a zero-trust environment. The work introduced a subjective logic model to track and score the reputation of roadside units, then used a reinforcement learning model to optimize allocation of slice resources. [17] implemented a zero trust model as a factor within access control systems in a cloud native system by factoring in the user’s historical behavior and recommendations into the mix.

## 3. Zero-trust and the 5G/6G, V2I, and V2X Environments

The transition to 6G will integrate a diverse array of devices into V2X networks to support autonomous vehicles and enhance pedestrian safety. The critical nature of this communication requires a security framework that is resilient to malicious action, such as one that employs zero trust principles. As defined by the National Institute of Standards and Technology (NIST), the zero-trust paradigm is fundamentally based on the principle that "there is no implicit trust granted to assets or user accounts based solely on their physical or network location (i.e., local area networks versus the internet) or based on asset ownership” [3]. Therefore, every network access request must be authenticated, authorized, and continuously monitored. In an environment where vehicles interact with roadside units to offload tasks and receive shared situational awareness data, a malicious actor can endanger passenger safety. Specifically, RSUs are vulnerable to attacks from malicious vehicles which can then inject false data or overwhelm the RSU, causing an outage. Similarly, in the case of direct Vehicle to Vehicle communication (through the sidelink channel), there is no implicit trust on account of both claiming to be vehicles. Instead, each vehicle must be able to independently authenticate the other before communication can begin. Once authenticated, both vehicles continuously monitor and revalidate trust as long as communication is maintained.

## 2. Current System Architecture and Testbed Description at our Lab.

The current testbed, depicted in Fig. 1, provides an environment for experimenting with 5G, Zero Trust, and V2X communications with hardware in the loop. The 1/10 scale vehicles used allow streaming of real sensor data, camera feeds, and LIDAR data, creating realistic and real-time network traffic. Three types of vehicles are present: 2 x Quanser QCar 2, Quanser QDrone 2, and a Quanser QBot. These vehicles run on a roadway map, with a motion capture system available to provide ground truth location data. The QCar 2 is a 1/10 scale autonomous vehicle with 360-degree cameras, a LIDAR sensor, and a front-facing depth camera. These sensors allow for realistic autonomous driving scenarios, such as platooning or shared awareness, to be implemented.

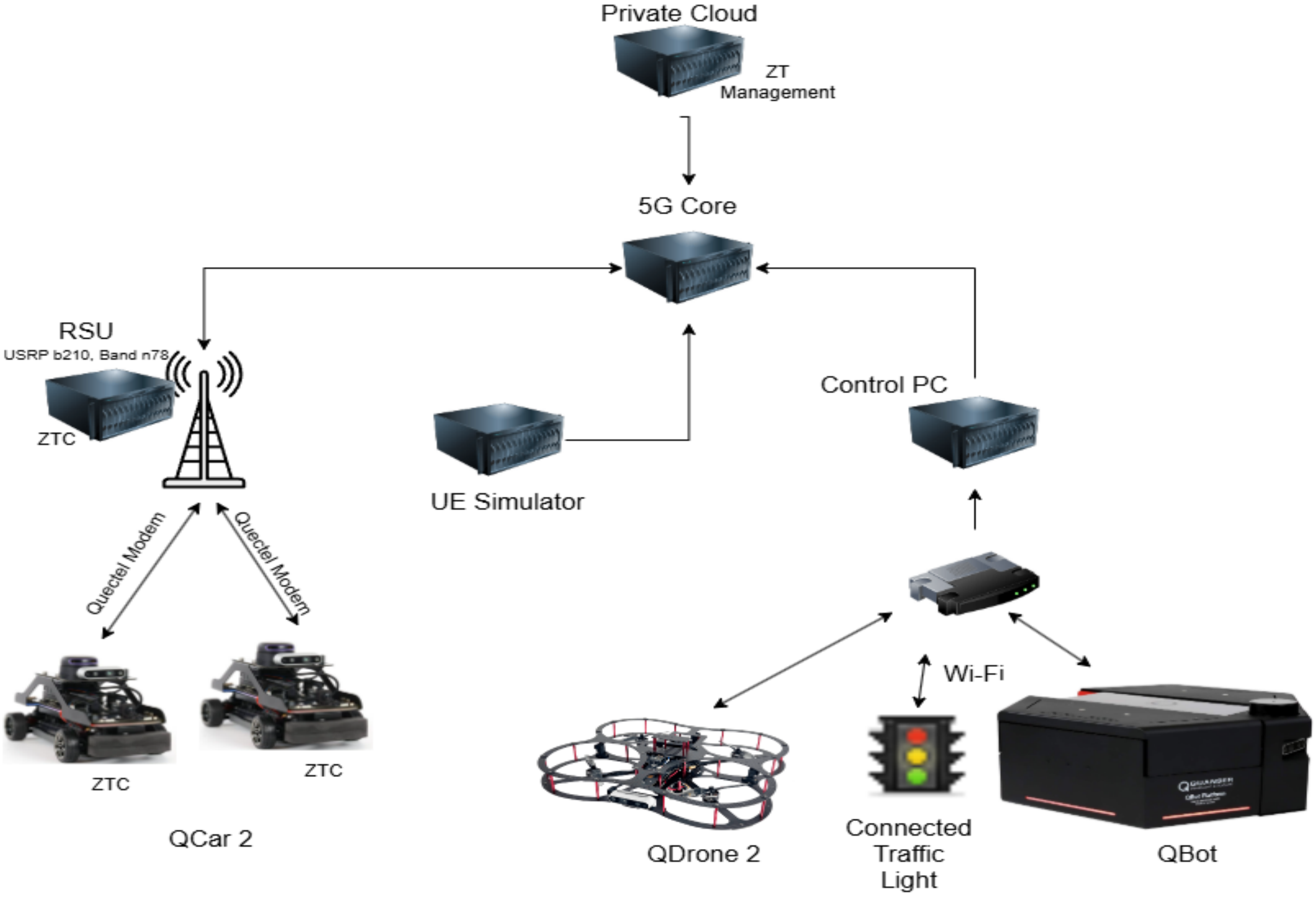

Figure 1: Current Lab Architecture

Crucially, the onboard computer also allows the zero-trust controller to run on-vehicle in real-time. The QCar 2’s are connected to the 5G network through Quectel RM-520N modems in carrier boards. Each car has a SIM Card provisioned and installed in the carrier board. A USRP B210 Software Defined Radio (SDR) serves as the gNB, operating on band n78 (3600Mhz). This SDR is driven by a MEC server. This MEC server acts as a roadside unit for this deployment, hosting the V2X application and critical V2X slice UPF, minimizing latency. The V2X application can ingest and store sensor and movement data from the car and enable shared awareness. The zero-trust controller on the MEC performs two functions: authentication of OpenAirInterface (OAI) is used for the 5G Standalone core network. The core network runs on a Dell Server as docker containers. Prometheus and Grafana provide granular metrics and visualization for core network services, and provide a source of training data to automate slice orchestration based on container load and QoS metrics. The zero-trust manager can also reside on this server. The current scenario deploys two slices. Slice 1 serves the QCar 2 for V2X and autonomous driving use case and consists of NRF1, SMF1, and UPF1. This slice is intended to simulate URLLC. Slice 2, consisting of NRF2, SMF2, and UPF2, is used to provide general non-critical infotainment services. An additional server attached to the core network hosts three UE simulators, UERANSIM, gnbsim, and OAI-GNB. These are used to provide background network traffic for congestion simulation.

Figure 2 depicts real time results form our testbed for OpenAirInterface metrics tracked via Grafana.

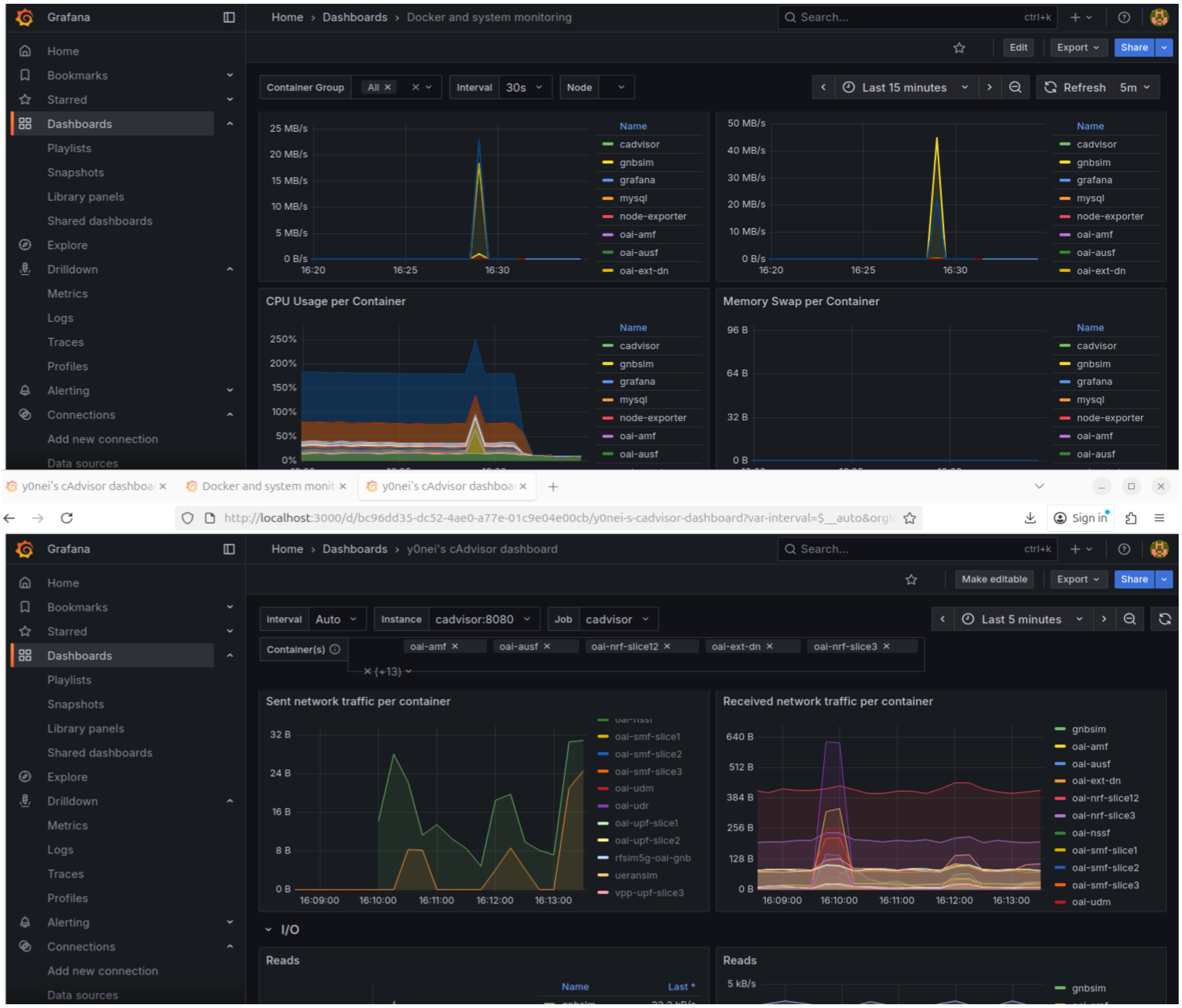

Figure 2: OpenAirInterface metric tracking via Grafana

## 4. The Proposed Zero-Trust System Architecture

The aim of this ZT architecture is to protect 6G connected autonomous vehicles from malicious information being shared during cooperative driving and shared situational awareness scenarios. As seen in Figure 3, two network slices are instantiated. One slice serves critical V2X needs, such as sensor data sharing. The other slice serves non-critical vehicle needs, such as vehicle telemetry or music streaming. Each vehicle has an onboard zero trust controller. Vehicles connect to an RSU within communication range via a 5G connection. The RSU authenticates the vehicle, then authorizes it to begin sending localization, perception, and planning information from the vehicle. This information is used to determine if the vehicle is trusted and the risk level associated with the vehicle via the ZT data flow outlined in section 6.

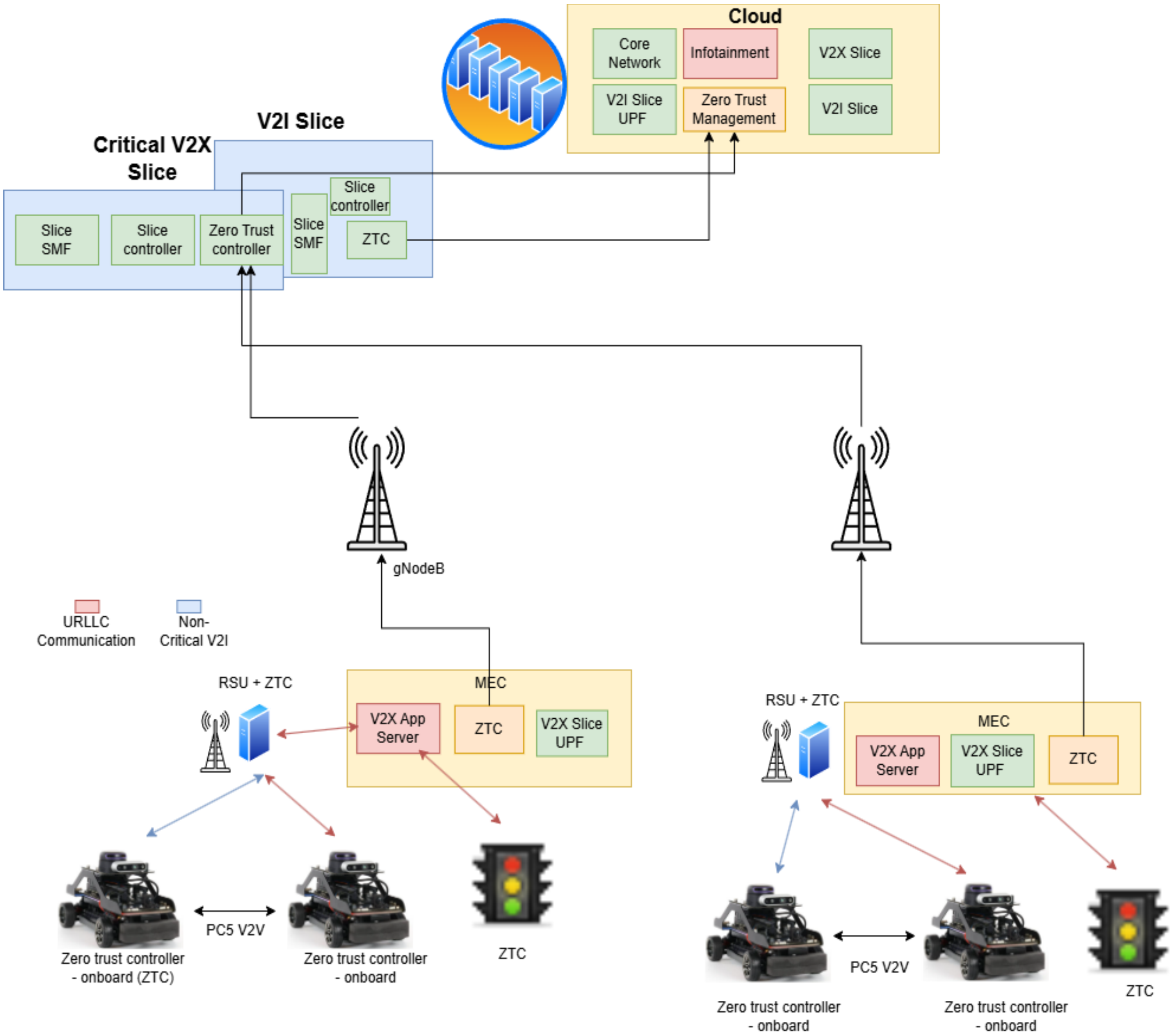

Figure 3: Proposed Zero-Trust architecture for V2X with Network Slicing in 5G

## 5. The Proposed Zero Trust Data Flow:

The proposed zero trust data flow operates under the principle of "never trust, always verify" by continuously authenticating every data exchange between vehicles (On-Board Units or OBUs) and RSUs. In this vehicle and RSU scenario, the flow involves an initial mutual authentication, continuous verification of identity and device health, and real-time behavior analysis to detect anomalies and malicious activity, ensuring data integrity and system security.

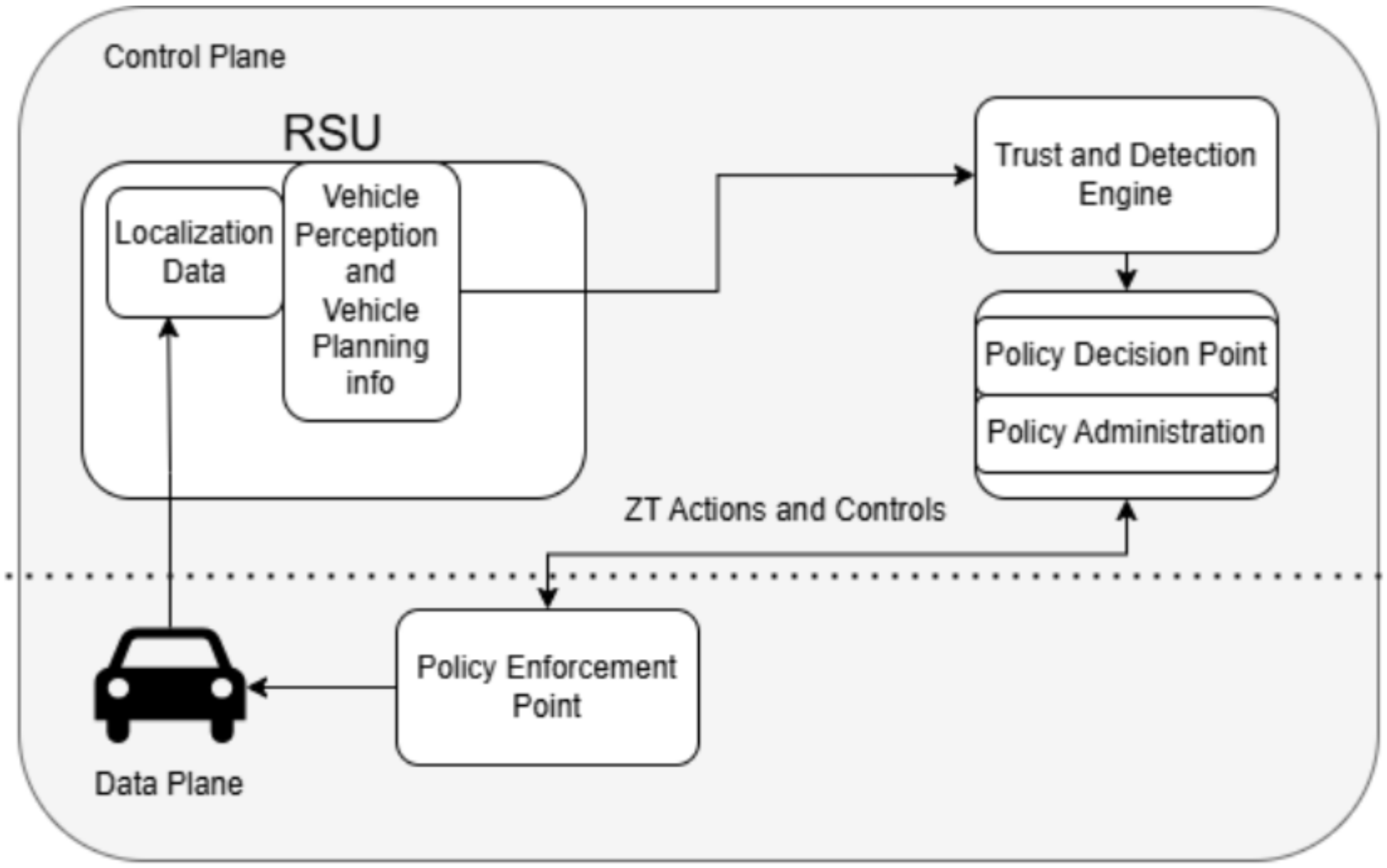

Figure 4: Zero trust data flow

As Figure 4 depicts, the ZT data flow process includes the following processes:

1. **The initial authentication process**. Before any communication, the vehicle and RSU must mutually authenticate each other. This involves verifying their identities, which can be done using cryptographic identities, decentralized identifiers, and verifiable credentials bound to the vehicle and infrastructure. Authentication isn't a one-time event. Both vehicles and RSUs must continuously prove their identity and the health of their data to maintain access.
2. **Data Transmission:** When a vehicle or RSU sends a message (e.g., a safety warning or traffic alert), the message is accompanied by its identity proof and a digital signature. The Vehicle sends its localization data to the nearest RSU along with the vehicle perception and planning information. This information is used by the Trust and Detection Engine (TDE) to verify the vehicle and evaluate the trust level. Transmitted messages and Data are encrypted both in transit and at rest to prevent eavesdropping and tampering attacks.
3. **Continuous Verification:** The TDE continuously verifies the authenticity and integrity of the message, checking the sender's identity and ensuring the data has not been tampered with.
4. **Real-time Behavior Analysis:** Once the verification process is done, an embedded detection engine in the TDE constantly analyzes the behavior of communicating RSU. If a vehicle suddenly reports a location that conflicts with its path, or an RSU sends inconsistent signals, it's flagged as a potential anomaly.
5. **Trust Evaluation:** Based on continuous verification and behavior analysis, the TDE assigns a trust value to each communicating RSU. This value is updated in real-time.

6. **Micro-segmentation:** The network is broken down into small, isolated segments between the RSUs and the TDE with specific access controls. This prevents a compromised node from moving laterally to other parts of the network.
7. **Access Control:** Access to resources or the ability to send further data is granted or revoked based on each RSU's trust evaluation and its current context. If an RSU's trust value drops too low, it may be blocked from further access. An access control decision is made by the policy decision point (PDP) and the policy enforcement point (PEP). The PDP is the component that makes access control decisions, while the PEP is the component that acts on those decisions to enforce policies. The PEP is like a bouncer that sends a request to the PDP (the judge) to decide whether to grant access, and the PEP then physically blocks or allows entry based on the PDP's ruling.
8. **Least Privilege Access:** Vehicles and RSUs are granted only the minimum access necessary by the PDP and PEP to perform their functions, and this access is re-evaluated in real-time.

## 6. Conclusion and Future Work

This work introduces a novel zero-trust model tailored to protect autonomous vehicles in 6G networks. This framework aims to safeguard vehicles from malicious actors through continuous authentication and authorization, supplemented by localization, perception, and planning information from the vehicle. Additionally, we introduce our hardware-in-the-loop 5G vehicle testbed. This testbed provides an extensible 5G Standalone network for evaluating zero trust, V2X, and network slicing concepts in both hardware and software. We plan to continue developing this testbed and implement the proposed framework in order to benchmark the ZT security against conventional methods.

## 7. Acknowledgement

This work was supported by the Korea Institute for Advancement of Technology (KIAT) grant funded by the Korean government (Ministry of Industry, Trade, and Resources) (Project No : P0028063, Development of AI-based Vehicle Teleoperation Technology Enabled by Dynamic B5G/6G Network Slicing)

## 8. References

[1] Bruno Mendes, Marco Araújo, Adriano Goes, Daniel Corujo, Arnaldo S.R. Oliveira, Exploring V2X in 5G networks: A comprehensive survey of location-based services in hybrid scenarios, Vehicular Communications,Volume 52, 2025,100878, ISSN 2214-2096, https://doi.org/10.1016/j.vehcom.2025.100878.

[2] Kholidy, H.A. Dynamic network slicing orchestration in open 5G networks using multi-criteria decision making and secure federated learning techniques. Cluster Computing 28, 237 (2025). https://doi.org/10.1007/s10586-024-04955-w

[3] https://www.nist.gov/publications/Zero-Trust-architecture

[4] https://dodcio.defense.gov/Portals/0/Documents/Library

[5] Zero Trust Maturity Model April 2023 Version 2.0, https://www.cisa.gov/sites/default/files/2023-04/zero_trust_maturity_model_v2_508.pdf,

[6] https://standards.globalspec.com/std/14615774/p3219-d2-0

*[7] Malak Annabi, Abdelhafid Zeroual, Nadhir Messai, arXiv:2504.05485v1 [cs.CR] 07 Apr 2025 Towards Zero Trust Security in Connected Vehicles: A Comprehensive Survey*

[8] Ben DawsonHadi Tabatabaee MalaziHadi Tabatabaee MalaziAqeel H. KazmiAqeel H. KazmiSaqib Rasool Chaudhry, "A Zero-Trust Approach for Cooperative Vehicular Networks: A Motorway Use Case", January 2025 IEEE Systems Man and Cybernetics Magazine 11(1):11-22 DOI: 10.1109/MSMC.2024.3441208

[9] K. M. Arfvidsson et al., "Small-Scale Testbed for Evaluating C-V2X Applications on 5G Cellular Networks," 2024 IEEE Intelligent Vehicles Symposium (IV), Jeju Island, Korea, Republic of, 2024, pp. 149-155, doi: 10.1109/IV55156.2024.10588559.

[10] Z. He et al., "Ramp Cast: Traffic Management Geocast Study in Indiana Highways Using C-V2X Technology," 2024 IEEE 27th International Conference on Intelligent Transportation Systems (ITSC), Edmonton, AB, Canada, 2024, pp. 2104-2109, doi: 10.1109/ITSC58415.2024.10920147.

[11] X. Limani, V. Charpentier, A. Troch, M. Camelo, J. M. Marquez-Barja and N. Slamnik-Kriještorac, "Network Slicing as the Ultimate Enabler of Enhanced Service Quality in Vehicular-to-Everything (V2X) World," 2024 IEEE 100th Vehicular Technology Conference (VTC2024-Fall), Washington, DC, USA, 2024, pp. 1-5, doi: 10.1109/VTC2024-Fall63153.2024.10757617.

[12] T. E. Toufik Djaidja, B. Brik, A. Boualouache, S. M. Senouci and Y. Ghamri-Doudane, "DRIVE-B5G: A Flexible and Scalable Platform Testbed for B5G-V2X Networks," GLOBECOM 2022 - 2022 IEEE Global Communications Conference, Rio de Janeiro, Brazil, 2022, pp. 2800-2805, doi: 10.1109/GLOBECOM48099.2022.10001231.

[13] Yousseef, Amal, Shalaka Satam, Banafsheh Saber Latibari, Mai Abdel-Malek, Soheil Salehi, and Pratik Satam. "Zero Trust-based Decentralized Identity Management System for Autonomous Vehicles." arXiv preprint arXiv:2509.25566 (2025).

[14] H. A. Kholidy et al., "Toward Zero Trust Security IN 5G Open Architecture Network Slices," MILCOM 2022 - 2022 IEEE Military Communications Conference (MILCOM), Rockville, MD, USA, 2022, pp. 577-582, doi: 10.1109/MILCOM55135.2022.10017474.

[15] Kholidy, H.A. (2025). A Novel Blockchain Approach for Continuously Authenticating UAVs to Achieve Zero Trust Principles in 5G-Enabled UAVs. In Nordic e-Infrastructure Tomorrow. NeIC 2024. Communications in Computer and Information Science, vol 2398. Springer, Cham. https://doi.org/10.1007/978-3-031-86240-3_1

[16] Min Hao, Dongdong Ye, Siming Wang, Beihai Tan, Rong Yu, “URLLC resource slicing and scheduling for trustworthy 6G vehicular services: A federated reinforcement learning approach”, Physical Communication, Volume 49,2021,101470,ISSN 1874-4907, https://doi.org/10.1016/j.phycom.2021.101470.

[17] H. A. Kholidy et al., "Secure the 5G and Beyond Networks with Zero Trust and Access Control Systems for Cloud Native Architectures," 2023 20th ACS/IEEE International Conference on Computer Systems and Applications (AICCSA), Giza, Egypt, 2023, pp. 1-8, doi: 10.1109/AICCSA59173.2023.10479308.